# Evidence for a Prograde-spinning Neutron Star in HMXB 4U 1538-522 Revealed by Fluorescent Iron Line Timing

Takuto Narita (成田拓仁)[1,2], Yujirou Saitou[2], Teruaki Enoto (榎戸輝揚)[2,3], Shun Inoue[2], Yutaro Nagai[2], Takeshi Go Tsuru[2], and Keita Hasegawa[2]

[1] RIKEN Pioneering Research Institute (PRI), 2-1 Hirosawa, Wako, Saitama 351-0198, Japan; takuto.narita@riken.jp
[2] Department of Physics, Kyoto University, Kitashirakawa Oiwake, Sakyo, Kyoto 606-8502, Japan; enoto.teruaki.2w@kyoto-u.ac.jp
[3] RIKEN Center for Advanced Photonics (RAP), 2-1 Hirosawa, Wako, Saitama 351-0198, Japan

**Abstract**

Strong pulsar kicks during supernova explosions in binary systems are thought to produce a fraction of retrograde-spinning neutron stars (NSs) in high-mass X-ray binaries (HMXBs) with wider orbital separations. However, it is usually difficult to measure the spin direction of an NS, prograde or retrograde, relative to the orbital motion. Here, we report clear evidence for a “prograde”-spinning NS in the HMXB 4U 1538−522. We performed spin- and orbital-phase-resolved spectral analyses using archival NuSTAR, NICER, and Suzaku data, deriving a spin-folded profile for the pulsating Fe K$\alpha$ fluorescence emission line with a period of approximately 526.5 s. We then calculated the time lag of the Fe K$\alpha$ line relative to the pulsed X-ray continuum using cross-correlation analysis as a function of the 3.7 day orbital phase. Assuming that the Fe K$\alpha$ emission originates from material preferentially distributed toward the companion star, irradiated by the X-ray pulsar, the phase lag can be modeled analytically based on two factors: the light-crossing time within the binary system ($\lesssim$57 s) and the rotating NS lighthouse lag ($\sim$0–520 s). This comparison allows us to discriminate between prograde and retrograde scenarios, leading to the conclusion that the observed time delay is consistent with a prograde-spinning NS. This Fe K$\alpha$ line methodology could provide a simple and effective new methodology for measuring the spin–orbital alignment of NSs in binary systems.

## 1. Introduction

Many stars form binary systems (G. Duchêne & A. Kraus 2013). In such systems, the directions of the rotational and orbital angular momenta typically tend to be coaligned due to their shared formation mechanisms and subsequent tidal effects (e.g., D. P. Fleming et al. 2019), but they are not necessarily aligned in all cases (e.g., A. B. Justesen & S. Albrecht 2020). For example, within our solar system, Venus exhibits retrograde rotation, spinning in the direction opposite to its orbital motion. Similarly, the rotation axis of Uranus is inclined by $98^\circ$ relative to its orbital plane. Beyond the solar system, exoplanet studies have shown that many hot Jupiters exhibit spin–orbit misalignment (C. A. Watson et al. 2011), revealed by apparent radial velocity changes as a transiting exoplanet obscures portions of the primary star (the Rossiter–McLaughlin effect; D. B. McLaughlin 1924; R. A. Rossiter 1924) or by light-curve shape differences in surface brightness between the poles and the equator (gravity darkening; M. K. Herman et al. 2018). In solar-type binary systems with orbital separation exceeding 30–40 au, spin–orbit alignment is often found to be insignificant (A. Hale 1994). This suggests that during the formation process of binary stars, initial alignment can be disrupted by mechanisms such as the splitting and mechanical interaction of turbulence (M. R. Bate et al. 2010; M. R. Bate 2018).

Although several methods have been proposed to measure the alignment between rotational and orbital directions in various binary systems, such observations are limited in studies of high-mass X-ray binaries (HMXBs) hosting neutron stars (NSs). One of the few previous examples is HMXB GX 301−2, of which the spin period is considered to be close to equilibrium. While a retrograde NS was proposed by the observation of a rapid spin-up behavior (J. Mönkkönen et al. 2020), the prograde possibility was also suggested (J. Liu 2020). In this Letter, we propose a new and simple method to determine the NS spin direction relative to its orbital motion using the pulsating fluorescent Fe K$\alpha$ line.

As the method proposed here is particularly suitable for bright X-ray pulsars with short binary periods and long NS rotation periods, we selected the massive wind-fed X-ray binary 4U 1538−522 (R. Giacconi et al. 1974), which has an orbital of 3.7 days. This system consists of a B0.2Ia-type supergiant (QV Nor; G. E. Parkes et al. 1978) and a $\sim$527 s spinning NS. The surface magnetic field of this NS is estimated to be $\sim 2 \times 10^{12}$ G from cyclotron resonance scattering features (CRSFs) at $\sim$20 keV (G. W. Clark et al. 1990; N. R. Robba et al. 2001). The high inclination angle ($i = 68^\circ$–$78^\circ$; M. L. Rawls et al. 2011), which is close to edge-on, results in an eclipse lasting over $\sim$10% of the orbit. The distance is $6.6^{+1.4}_{-2.1}$ kpc as measured by Gaia (R. M. Arnason et al. 2021), which we assume throughout the present work. There are still two possibilities for the orbital solution, circular or elliptical orbits These include a high eccentricity case ($e = 0.174 \pm 0.015$, G. W. Clark 2000; $e = 0.18 \pm 0.01$, U. Mukherjee et al. 2006) and a low eccentricity case ($e < 0.058$, B. C. Rubin et al. 1997; $e = 0.08 \pm 0.05$, K. Makishima et al. 1987). The recent work by M. L. Rawls et al. (2011) examined the binary parameters for both solutions and reported the possibility of the lowest-mass NS of $0.996M_\odot$ for the circular orbit and $0.874M_\odot$ for the elliptical orbit, where $M_\odot$ is the solar mass. Figure 1 shows the schematic illustration of this binary.

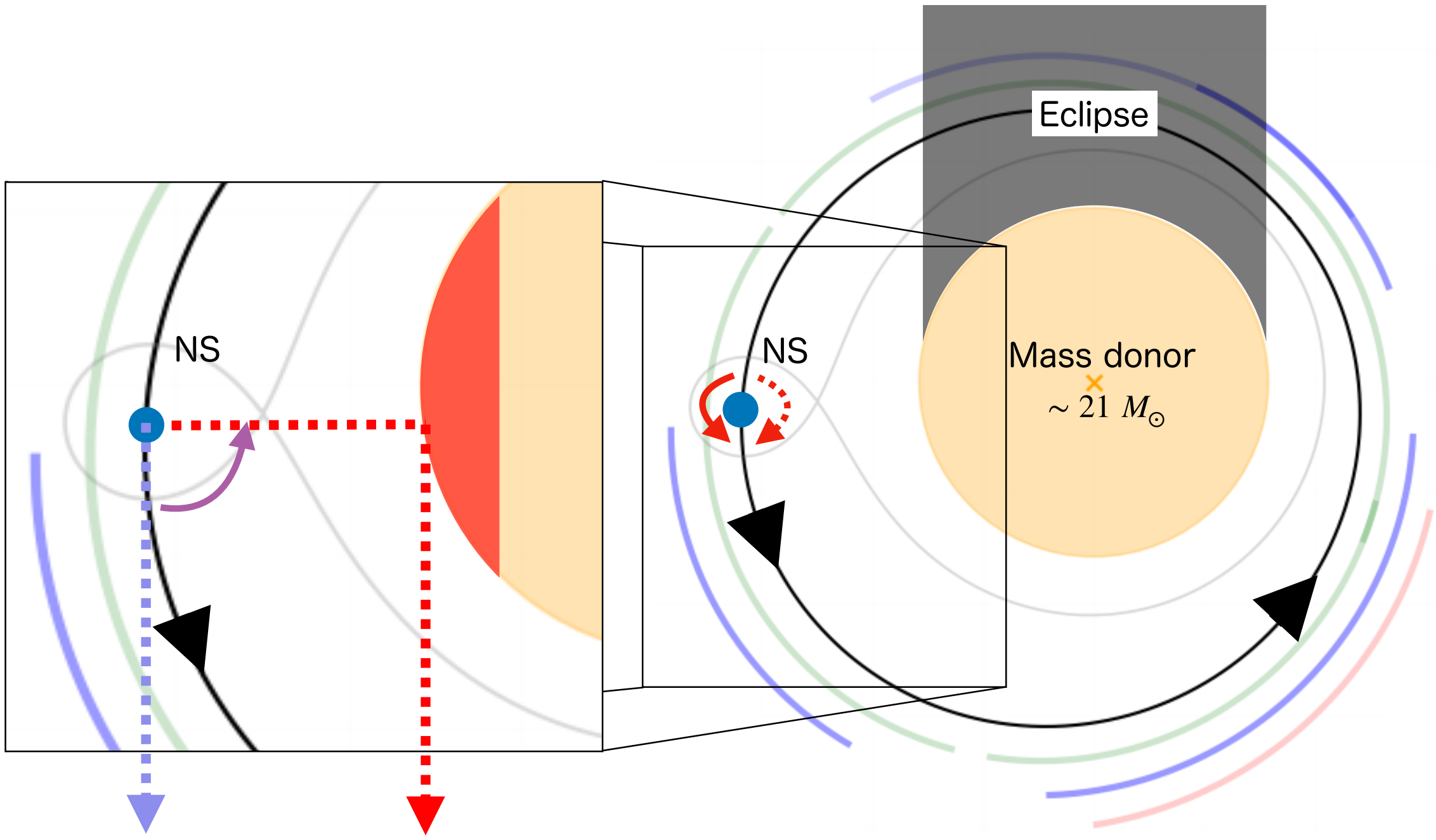

**Figure 1.** Schematic face-on view of the eclipsing HMXB 4U 1538−522 consisting of the B0.2Ia supergiant QV Nor ($20.72M_\odot$) and a low-mass NS ($0.874M_\odot$). An ellipse orbit is assumed here, with stellar masses adopted from M. L. Rawls et al. (2011). The orbital phases covered by the observations are shown for NuSTAR (blue), NICER (green), and Suzaku (red). The Roche potential is overlaid, and the direction of the NS orbital motion and spin (prograde or retrograde) are indicated by arrows. The enlarged illustration highlights the time delay of the pulsating fluorescent Fe K$\alpha$ line relative to the direct X-ray continuum. The Fe K$\alpha$ emission region is shown in orange on the surface of the mass donor star. The observer is positioned at the bottom of the figure.

The X-ray spectrum of 4U 1538−522 exhibits a low-ionized fluorescent line of iron (Fe K$\alpha$) at 6.4 keV (e.g., P. B. Hemphill et al. 2016; Y. Hu et al. 2024). J. M. Torrejón et al. (2015) investigated the centroid energy of this iron emission line using Chandra HETG observations of Chandra, estimating the ionization parameter within the range of $-1 \leqslant \log \xi \leqslant 2$ and their Doppler velocity below 800 km $s^{-1}$. P. B. Hemphill et al. (2014) performed orbital and spin phase-resolved spectroscopy of the Suzaku observation in 2012, and found a time delay of the Fe K$\alpha$ line relative to the X-ray continuum. They argued that if this time delay (350 s) corresponded solely to the light-crossing time, the reflector would be positioned approximately $\sim$1 au from the X-ray pulsar. In this Letter, we interpret this large time lag as primarily originating from the NS rotation.

## 2. Analysis

We analyzed archival NuSTAR, Suzaku, and NICER data obtained from HEASARC, covering the entire orbit of 4U 1538−522. The total effective exposures consist of 179.7 ks of NuSTAR observed between 2016 and 2024 (ObsIDs 30201028002, 30401025002, 30602024002, 30602024004, and 31001016002, corresponding to $\Phi$ = 0.842–1.105, 0.483–0.723, 0.268–0.405, 0.800–0.945, and 0.431–0.743), 55.5 ks for NICER obtained on 2021 August 5–8 (ObsIDs 4594010101–4; $\Phi$ = 0.048–0.945), and 46.0 ks of Suzaku on 2012 August 10 (ObsID 407068010; $\Phi$ = 0.501–0.691). We utilized the standard analysis procedures within HEASoft version 6.34, employing the calibration database (CALDB) released on 20240311, 20240206, and 20181010 for NuSTAR, NICER, and Suzaku, respectively. The orbital phase $\Phi$ of the NS is calculated using the binary ephemeris from P. B. Hemphill et al. (2019), with the origin defined at the mid-eclipse. We further performed the barycentric corrections for all data, assuming the J2000 target coordinates of (R.A., decl.) = ($235\overset{\circ}{.}59734$, $-52\overset{\circ}{.}38599$).

We reprocessed the NICER data via the HEASoft command `nicerl2`. We then extracted the source and background spectra based on the SCORPEON model via `nicerl3`, incorporating the appropriate response files. For NuSTAR, we calibrated and filtered the FPMA and FPMB data using `nupipeline`. We extracted the source spectra via `nuproducts` from a circular region with a 35 pixel ($87''$) radius, whereas background spectra from an annular background region with inner and outer radii of 60 and 85 pixels, respectively. We analyzed Suzaku XIS 0, 1, and 3 data, which were operated in the 1/4 window mode. We extracted the source spectra from a circular region with a $2'$ radius, whereas background spectra were extracted from two rectangular background regions $5'$ apart from the center of the source with $1.5 \times 4.0$ arcmin$^2$ area. We also generated necessary response files with `xisrmfgen` and `xissimarfgen`.

First, we performed spin-averaged and orbital phase-resolved spectroscopy with the Xspec package (version 12.14.1). We fitted the 1–10 keV NICER and 1–10 keV Suzaku spectra using the power-law model (`pow` in the Xspec terminology) modified by the photoabsorption (`tbabs`) and partial covering absorption (`tbpcf`), of which the column density and covering fraction are variable as a function of the orbital phase. We also added the Gaussian Fe K$\alpha$ emission line (`Gauss`) with the line width fixed to zero because the previous Chandra measurement reported the narrow width (<20 eV) of low-ionized Fe K$\alpha$ (J. M. Torrejón et al. 2015). To account for interstellar absorption, we modified the intrinsic spectrum by adding the fixed interstellar absorption with the hydrogen equivalent column density of $7.3 \times 10^{21}$ cm$^{-2}$ (HI4PI

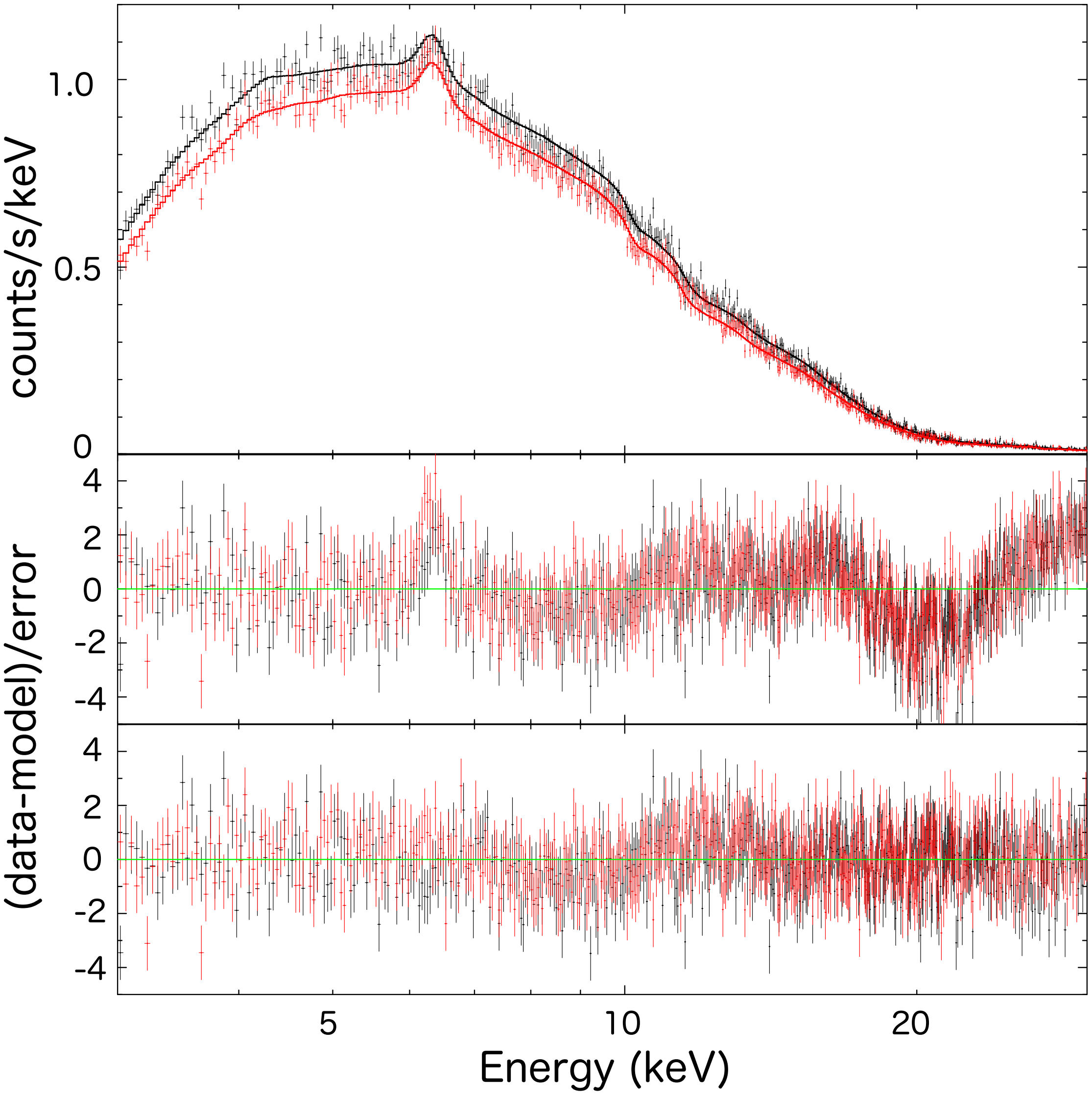

**Figure 2.** A spectral fitting example of NuSTAR (ObsID 30201028002) obtained on 2016 August 11 with 43.8 ks exposure (top panel). The top panel displays the observed spectra from both FPMA (black points) and FPMB (red points) along with the best-fit model (solid lines). The residuals are shown in the middle and bottom panels for models with and without the Fe K$\alpha$ Gaussian component and CRSF component, respectively.

Collaboration et al. 2016). Thus, the X-ray flux is described as $\mathtt{tbabs}_{\rm f} \times (\mathtt{tbabs}_{\rm v} \times \mathtt{tbpcf}_{\rm v} \times \mathtt{pow} + \mathtt{Gauss})$, where subscripted f and v represent fixed and time-variable parameters, respectively.

We also fitted the 3–30 keV NuSTAR spectrum using the power-law model, incorporating additional high-energy cutoff (`highecut`) to account for the high-energy rollover and the CRSF via the Gaussian absorption model (`gabs`). Thus, we expressed the spectral model as $\mathtt{tbabs}_{\rm f} \times (\mathtt{tbabs}_{\rm v} \times \mathtt{highecut} \times \mathtt{pow} + \mathtt{Gauss}) \times \mathtt{gabs}$. We omitted the partial covering absorption for the NuSTAR analysis because such absorption is prominent only in the soft X-ray band. Figure 2 presents an example of this NuSTAR spectral fitting.

Next, we conducted spin-phase-resolved spectroscopy using a 20-point running average across the spin period, with each averaging window set to 25% of the spin period. We compared the derived Fe K$\alpha$ flux with the X-ray continuum on 256-bin pulse profiles. Figure 3 shows NuSTAR pulse profiles of the X-ray continuum and Fe K$\alpha$ flux. Because X-ray photons with energies above 7.1 keV are required to ionize iron K-shell electrons, we extracted the continuum profiles in the 7.11–79.0 keV (NuSTAR) and 7.11–10.0 keV bands (Suzaku and NICER). While the continuum shows a double-peak profile, the Fe K$\alpha$ line exhibits single- or double-peak profiles. We observed that the phase of the dominant Fe K$\alpha$ peak tends to be delayed relative to that of the continuum at certain orbital phases.

To quantitatively evaluate this spin phase lag $\Delta\phi$, we defined the cross-correlation coefficient $C(\Delta\phi)$ as

$$C(\Delta\phi) = \int_0^1 F(\phi) I(\phi - \Delta\phi) d\phi \tag{1}$$

$$= \sum_i F(\phi_i) I(\phi_i - \Delta\phi), \tag{2}$$

where $F(\phi)$ and $I(\phi)$ represent the Fe K$\alpha$ normalization and the continuum count rate at the spin phase $\phi$, respectively. Here, we assumed that the X-ray pulse profile illuminating the Fe K$\alpha$ reprocessing region is similar to that observed by us. This approximation is supported by the high orbital inclination of 4U 1538−522, $i = (67 \pm 1)^\circ$ (M. Falanga et al. 2015), for which both the observer and the reprocessing region lie approximately in the orbital plane. Figure 4 presents an example of this cross-correlation for the NuSTAR observation of ObsID 30602024002 at orbital phase 0.268–0.405. In this case, the correlation coefficient reaches its maximum at $\Delta\phi = 0.342$, which corresponds to a 180 s delay.

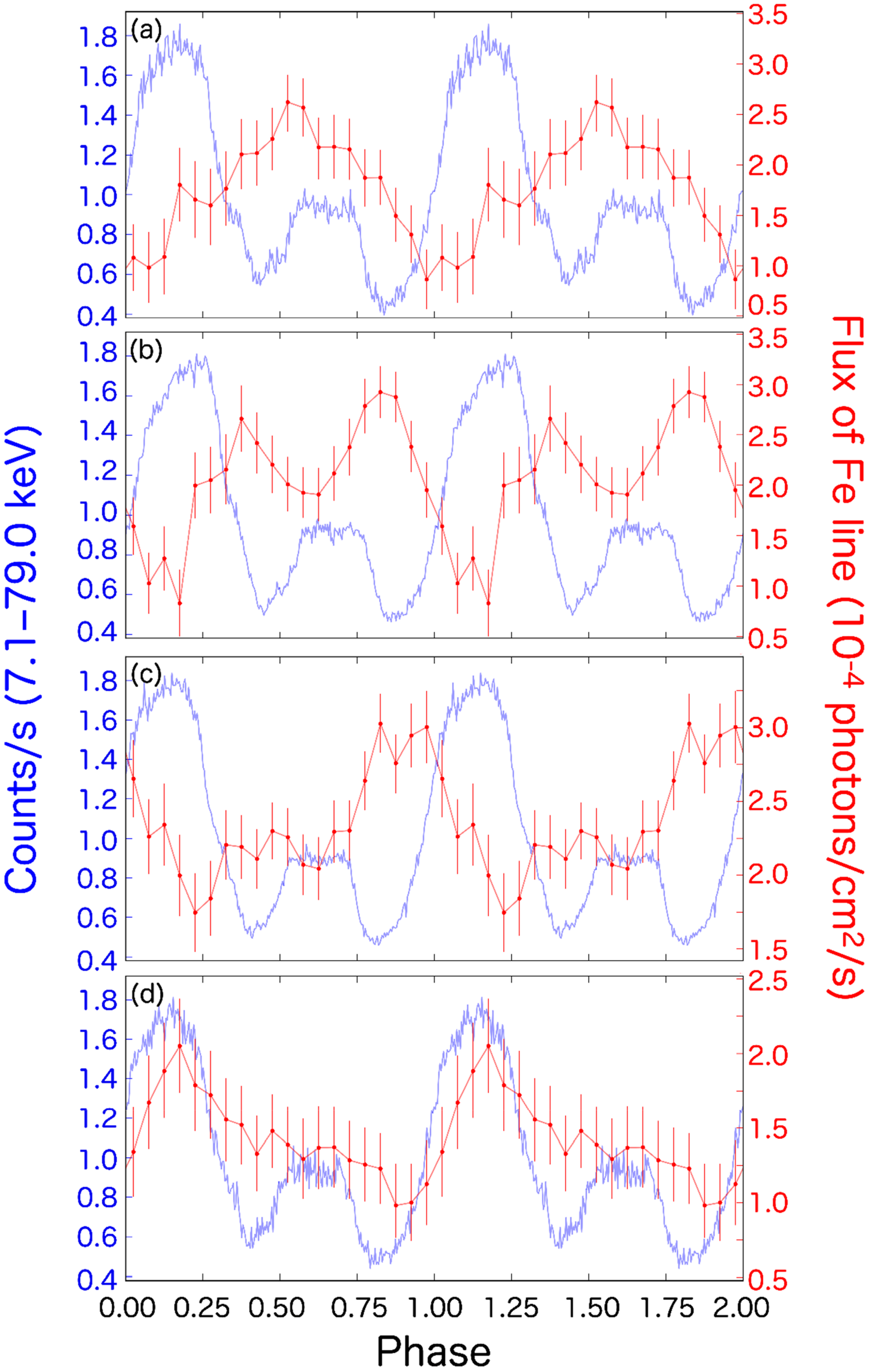

**Figure 3.** Examples of a pulse-phase-dependent Fe line flux of 4U 1538−522 obtained from NuSTAR observations. The panels show a comparison between the spin-phase-folded continuum count rate (blue) and photon flux of the Fe K$\alpha$ emission line (red). Panels (a)–(d) correspond to ObsIDs 30602024002, 30401025002, 31001016002, and 30602024004, respectively.

To evaluate the uncertainty (error) of the cross-correlation, we utilized Monte Carlo simulations. For each bin in the iron line profile, we randomly sampled the Fe K$\alpha$ normalization following the Gauss distribution derived from the best-fit spectral parameters to generate a synthetic Fe K$\alpha$ pulse profile $I_{\mathrm{MC}}(\phi)$. Then, we also calculated the cross-correlation between $F(\phi)$ and $I_{\mathrm{MC}}(\phi)$ and repeated this procedure for 10,000 samples. The bottom panel in Figure 4 presents the resulting distribution of these simulated phase shifts. From this distribution, we estimated the statistical uncertainty in the phase delay using the circular standard deviation (K. Mardia 1972), which accounts for the periodic nature of the spin phase. Figure 5 shows the measured phase delays, $\Delta\phi$, obtained from the data collected by the three satellites, as a function of the orbital phase, $\Phi$. We note that the running average applied to the spin-phase-resolved spectroscopy (Section 2) smooths the pulse profiles over a window of 0.25 spin cycles. The corresponding half-width of 0.125 cycles is indicated in Figure 5 to illustrate the phase scale affected by this smoothing.

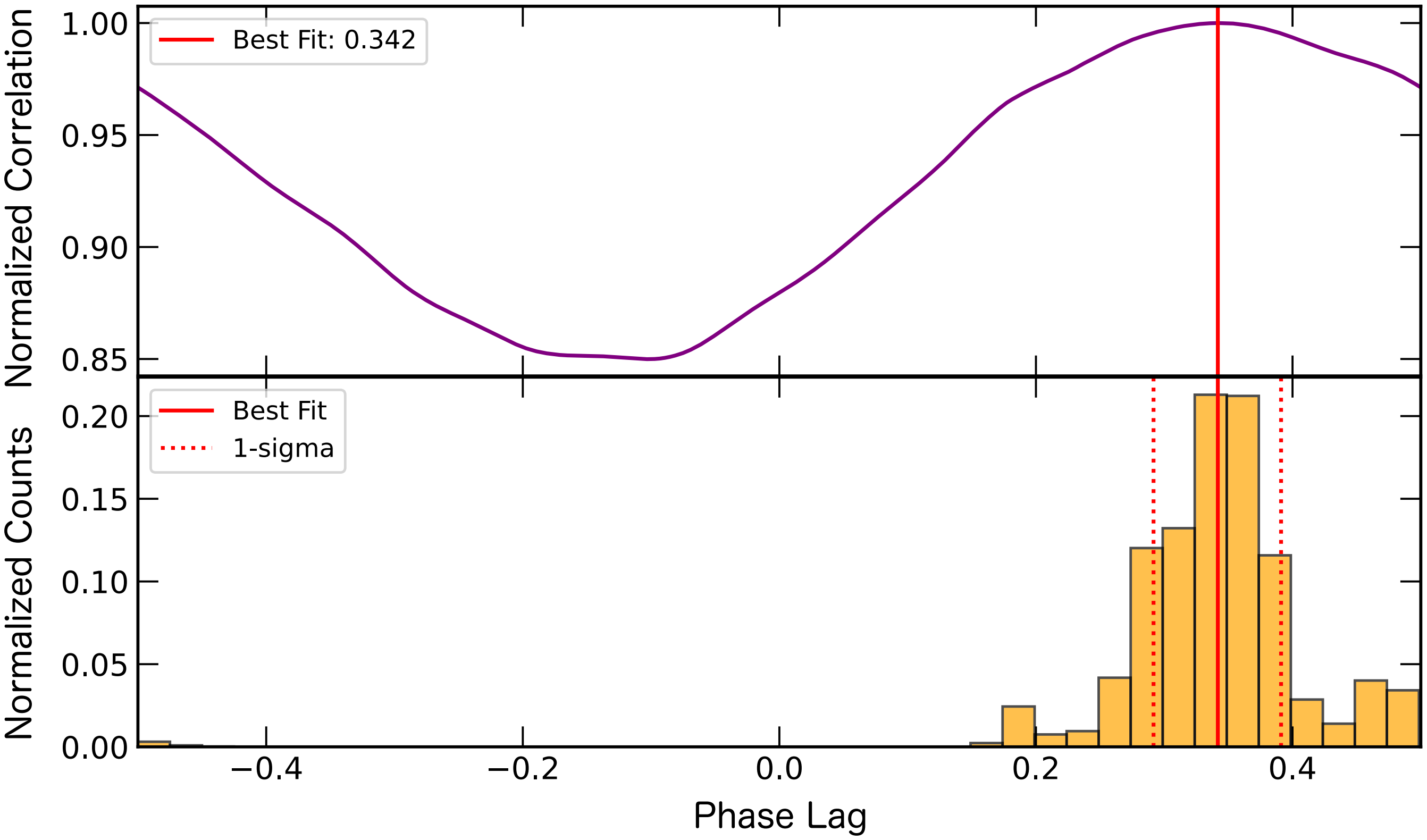

**Figure 4.** Example of the cross-correlation analysis for the NuSTAR observation of ObsID 30602024002. Top: normalized cross-correlation function between the continuum light curve and the Fe line profile (purple line). The correlation is calculated by shifting the continuum relative to the Fe line. The red solid line indicates the best-fit phase shift ($\Delta\phi(\Phi)$) that maximizes the correlation. Bottom: distribution of best-fit phase shifts obtained from 10,000 Monte Carlo realizations (orange histogram). The red solid and dotted lines represent the maximum likelihood value and the $1\sigma$ (68.3%) confidence intervals, respectively.

To assess the short-term stability of the measured phase delays, we divided each observation into three temporal segments and independently measured the Fe K$\alpha$ phase delay in each segment using the same cross-correlation method. The resulting phase delays differed from those obtained using the full exposure of each observation by no more than 0.125 spin cycles. The long-term variation in the phase delay appears to be negligible, given that the delays measured by Suzaku in 2012 and NuSTAR in 2019 are consistent within 0.125 spin cycles, as shown in Figure 5.

## 3. Discussion

### *3.1. Phase Delay and Prograde NS Spin*

When X-ray photons with energies exceeding the K-shell binding energy of 7.112 keV are irradiated on neutral or low-ionized Fe ions, inner-shell ionization occurs on the K-shell electrons. Subsequently, an L-shell electron fills the K-shell vacancy, resulting in the fluorescence Fe K$\alpha$ line emission at $\sim$6.40 keV. Our spectral fitting yields the Gaussian line center at $6.43 \pm 0.01$ keV, which is consistent with emission from neutral or low-ionized Fe ions from Fe I to Fe X (P. Palmeri et al. 2003; Y. Nagai et al. 2026). We use the ionization parameter $\xi$ defined as $\xi = L_{\rm x}/(n_{\rm e}d^2)$, where $n_{\rm e}$ and $d$ are the electron density and the distance from the X-ray source to the reflector, respectively. The above-stated ionic states correspond to $\log\xi \lesssim 1$, aligning with previous HETG spectroscopy that reported $\log\xi < 2$ (J. M. Torrejón et al. 2015). Because this range of the ionization parameter can be satisfied at the high-density reflector, the promising candidate is the stellar surface of the optical companion QV Nor. In fact, we obtain $\log\xi \lesssim 1$ by assuming a typical stellar surface density of $n_{\rm e} \sim 10^{11\text{–}13}\ {\rm cm}^{-3}$, an X-ray luminosity of $L_{\rm x} \sim 4 \times 10^{36}\ {\rm erg\ s}^{-1}$, and the distance between the NS and the companion surface is estimated to be $d = r - R_* \simeq 0.7R_* \simeq 7.7 \times 10^{11}$ cm, adopting a representative orbital separation of $r \simeq 1.7R_*$ and a companion radius of $R_* = (15.72 \pm 0.52)R_\odot$ (G. W. Clark 2000; M. L. Rawls et al. 2011). J. M. Torrejón et al. (2015) suggested that the Fe line predominantly originates in the dense stellar wind near the NS, within approximately one companion-star radius ($R_*$) of the NS, and this region includes the irradiated surface of the companion star, which is located approximately $0.7R_*$ from the NS. Based on these results, we assumed that the dominant pulsed Fe K$\alpha$ emission comes from material preferentially distributed toward the companion star, including its irradiated surface and the dense stellar wind on the companion-facing side of the NS.

Assuming that the pulsating Fe K$\alpha$ emission line is produced when the X-ray beam from the NS irradiates dense material between the NS and the optical primary star (Figure 1), we can analytically calculate the expected phase delay of the Fe K$\alpha$ line. The phase delay $\Delta\phi(\Phi)$ at a given orbital phase $\Phi$ is the sum of two components: the light-crossing phase delay $\Delta t_{\rm l.c.}$ and the rotating NS lighthouse delay $\Delta t_{\rm s.p.}$. We approximate the latter as the duration required for the NS beam to sweep from the line of sight to the observer to the center of the optical star, i.e.,

$$\Delta\phi(\Phi) = \Delta\phi_{\rm l.c.} + \Delta\phi_{\rm s.p.} \tag{3}$$

$$\Delta\phi_{\rm l.c.} \leqslant (r - R_*)(1 - \cos\theta)/cP_{\rm s} \tag{4}$$

$$\Delta\phi_{\rm s.p.} = \begin{cases} \theta/2\pi & \text{(prograde)} \\ 1 - \theta/2\pi & \text{(retrograde)} \end{cases}, \tag{5}$$

where $c$ is the speed of light, and $\theta$ is the angle between the observer and the optical companion seen from the NS, satisfying $\theta = 2\pi\Phi$. We calculated the theoretical curves in Figure 5 by assuming the orbital motion of the NS elliptical orbits according to M. L. Rawls et al. (2011) and by numerically comparing it with all the positions on the stellar surface. To approximately account for the finite angular extent of the companion star, we estimated the range of pulse phases over which the rotating X-ray beam can illuminate its surface. The angular semidiameter of the companion as viewed from the NS is given by $\psi = \arcsin(R_*/r)$, corresponding to a maximum full phase width of $\psi/\pi$. The effective phase range also depends on the portion of the irradiated surface visible to the observer, which varies with orbital phase. Rather than explicitly calculating the surface emissivity and visibility, we adopt a heuristic phase-dependent envelope,

$$\Delta\phi_{\rm error} = \frac{\psi}{\pi}\sin(\pi\Phi). \tag{6}$$

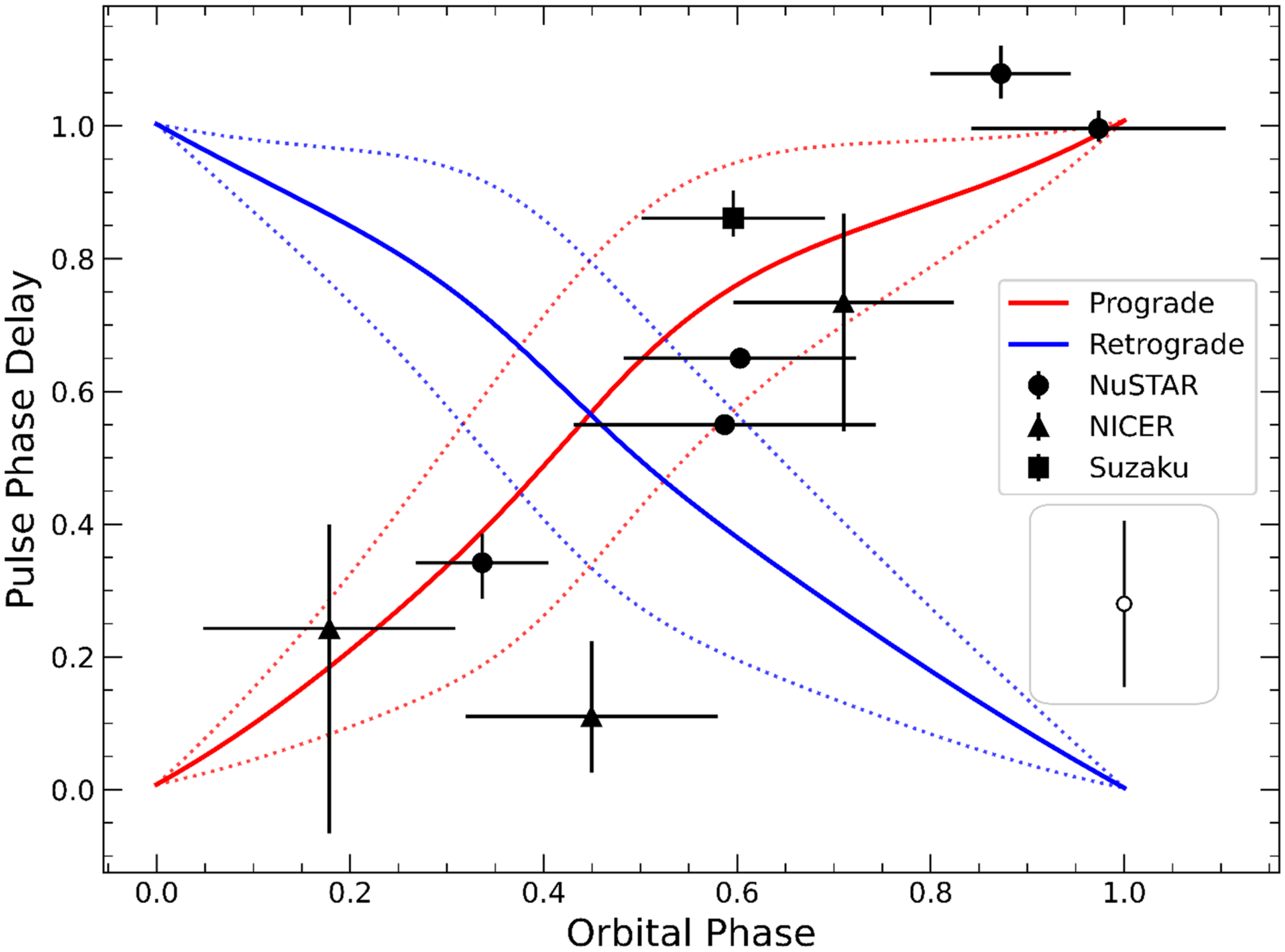

**Figure 5.** Time delay of the Fe fluorescent K$\alpha$ line $\triangle\phi$ relative to the X-ray continuum as a function of the binary orbital phase $\Phi$. The phase delay in the X-ray pulse profiles is evaluated through the cross-correlation function described in Figure 4. Assuming an elliptical orbit of the NS in 4U 1538−522, the solid lines show the theoretically expected phase delay center for prograde (red) and retrograde (blue) NS spin. The dashed lines indicate the duration during which the pulsar beam illuminates the optical donor star, taking into account the width of the X-ray pulse peak. The white point and black bar below the legend represent the systematic uncertainty introduced by the running average ($\pm 0.125$ in phase).

This expression approximates the full range of lighthouse phases associated with fluorescence from the companion surface. It does not include additional uncertainties arising from fluorescence produced in the surrounding stellar wind.

As shown in Figure 5, the observed phase delay shifts from $\Delta\phi \sim 0.0$ at $\Phi = 0.1$ to $\Delta\phi \sim 1.0$ at $\Phi = 0.9$. This total phase shift is nearly equivalent to one full NS spin period ($P_{\rm s} = 526.48$ s). Since the separation between the NS and the stellar surface is only 16.9–23.8 lt-s, such a large delay cannot be explained solely by the light-crossing phase delay ($\Delta\phi_{\rm l.c.} < 0.1$). Instead, the second delay term $\Delta t_{\rm s.p.}$ becomes dominant in the present case when $r - R_* \ll cP_{\rm s}$. The delay $\Delta t_{\rm s.p.}$ of a prograde spinning NS can explain the observed phase shifts. We note that the cross-correlation analysis determines the phase delay only modulo one spin cycle, introducing an ambiguity in phase unwrapping. Although an alternative phase-unwrapping convention could produce a decreasing trend with orbital phase, the observed phase delays appear to favor the prograde model over the retrograde model under our assumed reprocessing geometry.

In this Letter, to specifically distinguish the direction of NS rotation, we simply assumed that the orbital and rotation axes of the NS are coaligned. This simplification allows us to treat the NS X-ray beam as a straightforward rotating lighthouse. In reality, one could extract more information by accounting for the radiation pattern from the accretion column and modeling the orientation of the magnetic poles relative to the spin axis. Two types of X-ray radiation patterns were proposed: a “pencil beam,” which radiates vertically from the top surface of the column along the magnetic field at a low accretion rate, and a “fan beam,” which radiates laterally from the side of the column perpendicular to the magnetic field when the height of the accretion column increases at the increased X-ray luminosity (e.g., Y.-M. Wang & G. L. Welter 1981). The observed X-ray luminosity of 4U 1538−522, $\sim 10^{36}$ erg $s^{-1}$, suggests the situation is close to the critical luminosity between the two states. Consequently, the emission pattern likely includes both types of radiation. We leave such detailed modeling for future work.

### *3.2. Implication for the Supernova Explosion*

N. Brandt & P. Podsiadlowski (1995) conducted Monte Carlo simulations of supernova (SN) explosions in binary star systems leading to the formation of an NS-hosting HMXB. They investigated how an instantaneous pulsar kick during the SN explosion could cause misalignment between the orbital and NS spin directions. Assuming pulsar kicks in random directions according to the velocity distribution from A. G. Lyne & D. R. Lorimer (1994), they showed that up to 20% of NSs in HMXBs could exhibit retrograde rotation. In particular, they found a strong positive correlation between the post-SN binary orbital period and the retrograde probability, i.e., NSs become more likely to be retrograde in systems with longer orbital periods. The 3.7 day orbital period of 4U 1538−522, which is relatively short among known HMXBs, leads to a small expected retrograde fraction of $<5\%$ (see Figure 9 in N. Brandt & P. Podsiadlowski 1995). This theoretical prediction aligns with our finding of the prograde-spinning NS in 4U 1538−522. After the massive star in NS-hosting HMXBs undergoes an SN explosion, the remaining binary NSs may eventually merge, radiating a gravitational-wave (GW) event. Due to the precession caused by the spin–orbit and spin–spin coupling in general relativity, modulation in the GW waveform is expected if they are misaligned (T. A. Apostolatos et al. 1994). The GW detection efficiency may decrease if GW search templates do not take into account such precession (T. A. Apostolatos 1995). In black hole–NS binaries with large angular momentum, the detection efficiency drops significantly when the spin inclination angle exceeds $30^\circ$. Given that NS recoils may cause such misalignments in 30%–80% of systems, the detection efficiency can be reduced by up to a factor of 4 (V. Kalogera 2000). Therefore, eclipsing or high-inclination HMXBs are promising targets for applying this methodology. Statistically applying this method to other X-ray binaries (T. Enoto et al. 2019) will allow us to determine the ratio of prograde to retrograde NSs as a function of orbital period, providing information on pulsar kicks at progenitor SN.

## 4. Conclusion

The formation and evolutionary history of a binary system are reflected in the spin–orbit alignment between the rotational and orbital motions of its stars. While measuring the orbital and spin periods of a binary system is relatively straightforward, determining the actual spin–orbit alignment remains challenging. In this Letter, we reported the observational determination of the spin direction of the NS relative to its orbital motion in the HMXB 4U 1538−522. The X-ray spectrum of this binary exhibits an Fe K$\alpha$ emission line at 6.4 keV, which originates from fluorescence emission on material preferentially distributed toward the companion star. Using spin- and orbital-phase-resolved X-ray spectroscopy combined with pulse profile analyses, we measured the phase lag of this fluorescent Fe K$\alpha$ line relative to the X-ray continuum. We successfully explained the observed phase lag through the lighthouse effect of a prograde-spinning NS. This Fe K time-lag diagnostic provides a novel approach to investigating the SN explosion history of binary systems.

## Acknowledgments

We are grateful to Dr. Masahiro Tsujimoto and Mayu Tominaga for helpful discussions. We also thank Dr. Hiroyuki Uchida for useful discussion of data analysis. T.E. acknowledges support from JSPS KAKENHI grant No. JP26H02075.

*Facilities:* NICER, NuSTAR.

*Software:* astropy (Astropy Collaboration et al. 2013, 2018).

## ORCID iDs

Takuto Narita (成田拓仁) https://orcid.org/0009-0006-7889-6144
Teruaki Enoto (榎戸輝揚) https://orcid.org/0000-0003-1244-3100
Shun Inoue https://orcid.org/0000-0003-3085-304X
Yutaro Nagai https://orcid.org/0009-0003-9261-2740
Takeshi Go Tsuru https://orcid.org/0000-0002-5504-4903
Keita Hasegawa https://orcid.org/0009-0005-6562-7378

## References

Apostolatos, T. A. 1995, PhRvD, 52, 605

Apostolatos, T. A., Cutler, C., Sussman, G. J., & Thorne, K. S. 1994, PhRvD, 49, 6274

Arnason, R. M., Papei, H., Barmby, P., Bahramian, A., & Gorski, M. D. 2021, MNRAS, 502, 5455

Astropy Collaboration, Price-Whelan, A. M., Sipőcz, B. M., et al. 2018, AJ, 156, 123

Astropy Collaboration, Robitaille, T. P., Tollerud, E. J., et al. 2013, A&A, 558, A33

Bate, M. R. 2018, MNRAS, 475, 5618

Bate, M. R., Lodato, G., & Pringle, J. E. 2010, MNRAS, 401, 1505

Brandt, N., & Podsiadlowski, P. 1995, MNRAS, 274, 461

Clark, G. W. 2000, ApJL, 542, L131

Clark, G. W., Woo, J. W., Nagase, F., Makishima, K., & Sakao, T. 1990, ApJ, 353, 274

Duchêne, G., & Kraus, A. 2013, ARA&A, 51, 269

Enoto, T., Kisaka, S., & Shibata, S. 2019, RPPh, 82, 106901

Falanga, M., Bozzo, E., Lutovinov, A., et al. 2015, A&A, 577, A130

Fleming, D. P., Barnes, R., Davenport, J. R. A., & Luger, R. 2019, ApJ, 881, 88

Giacconi, R., Murray, S., Gursky, H., et al. 1974, ApJS, 27, 37

Hale, A. 1994, AJ, 107, 306

Hemphill, P. B., Rothschild, R. E., Cheatham, D. M., et al. 2019, ApJ, 873, 62

Hemphill, P. B., Rothschild, R. E., Fürst, F., et al. 2016, MNRAS, 458, 2745

Hemphill, P. B., Rothschild, R. E., Markowitz, A., et al. 2014, ApJ, 792, 14

Herman, M. K., de Mooij, E. J. W., Huang, C. X., & Jayawardhana, R. 2018, AJ, 155, 13

HI4PI Collaboration, Ben Bekhti, N., Flöer, L., et al. 2016, A&A, 594, A116

Hu, Y., Ji, L., Yu, C., & Yang, L. 2024, ApJ, 971, 120

Justesen, A. B., & Albrecht, S. 2020, A&A, 642, A212

Kalogera, V. 2000, ApJ, 541, 319

Liu, J. 2020, MNRAS, 496, 3991

Lyne, A. G., & Lorimer, D. R. 1994, Natur, 369, 127

Makishima, K., Koyama, K., Hayakawa, S., & Nagase, F. 1987, ApJ, 314, 619

Mardia, K. 1972, in Statistics of Directional Data, ed. K. Mardia (Academic), 18

McLaughlin, D. B. 1924, ApJ, 60, 22

Mönkkönen, J., Doroshenko, V., Tsygankov, S. S., et al. 2020, MNRAS, 494, 2178

Mukherjee, U., Raichur, H., Paul, B., Naik, S., & Bhatt, N. 2006, JApA, 27, 411

Nagai, Y., Enoto, T., Tsujimoto, M., et al. 2026, PASJ, 78, 735

Palmeri, P., Mendoza, C., Kallman, T. R., Bautista, M. R., & Meléndez, M. 2003, A&A, 410, 359

Parkes, G. E., Murdin, P. G., & Mason, K. O. 1978, MNRAS, 184, 73P

Rawls, M. L., Orosz, J. A., McClintock, J. E., et al. 2011, ApJ, 730, 25

Robba, N. R., Burderi, L., Di Salvo, T., Iaria, R., & Cusumano, G. 2001, ApJ, 562, 950

Rossiter, R. A. 1924, ApJ, 60, 15

Rubin, B. C., Finger, M. H., Scott, D. M., & Wilson, R. B. 1997, ApJ, 488, 413

Torrejón, J. M., Schulz, N. S., Nowak, M. A., et al. 2015, ApJ, 810, 102

Wang, Y.-M., & Welter, G. L. 1981, A&A, 102, 97

Watson, C. A., Littlefair, S. P., Diamond, C., et al. 2011, MNRAS, 413, L71